\documentclass{article}
\usepackage{spconf}

\usepackage{amsmath,amssymb,amsfonts}
\usepackage{bm}
\usepackage{booktabs}
\usepackage{cite}
\usepackage{silence}
\usepackage{caption}
\usepackage{graphicx}
\usepackage{hyperref}
\usepackage{makecell}
\usepackage{orcidlink}
\usepackage[tracking=true]{microtype}
\SetTracking[context=tighttable, spacing={-50*,0*,50*}]{encoding=OT1}{-30}
\usepackage{multirow}
\usepackage{textcomp}
\usepackage[normalem]{ulem}
\usepackage{xurl}
\usepackage[table]{xcolor}

\newcommand{\MC}[1]{\mathcal{#1}}
\newcommand{\MRM}[1]{\mathrm{#1}}
\newcommand{\TAG}[1]{{\mathrm{#1}}}
\newcommand{\VT}[1]{\mathbf{#1}_{}^{}}
\newcommand{\stz}{\rule{0mm}{2.3ex}}
\newcommand{\greycell}{\cellcolor{gray!40}}

\begin{document}

\title{Comparative Study and Analysis of Language-Queried\\Audio Source Separation Methods and Metrics}

\name{Julian Miguel von Aspern$^{\star}$\orcidlink{0009-0007-7725-776X} \quad Bruno Defraene$^{\dagger}$\orcidlink{0009-0002-7460-3341} \quad Anastasios Vafeiadis$^{\dagger}$\orcidlink{0000-0003-1102-5708} \quad Tim Fingscheidt$^{\star}$\orcidlink{0000-0002-8895-5041}}
\address{
  $^{\star}$ Institute for Communications Technology, Technische Universität Braunschweig \\
  Schleinitzstraße 22, 38106 Braunschweig, Germany \\
  $^{\dagger}$ NXP Semiconductors, Interleuvenlaan 80, 3001 Leuven, Belgium \\
  \texttt{\footnotesize\{julian.kabus, t.fingscheidt\}@tu-bs.de; \{bruno.defraene, anastasios.vafeiadis\}@nxp.com}
}

\maketitle

\ninept
{\scriptsize \noindent NOTE: This work has been submitted to the IEEE for possible publication. Copyright may be transferred without notice, after which this version may no longer be accessible.}
\vspace{-6pt}

\begin{abstract}
\vspace{-5pt}
Language-queried audio source separation (LASS) enables the extraction of sound sources specified by text prompts, yet its evaluation remains fragmented across distortion-based, semantic, distributional, and learned metrics. It is unclear which metrics best align with human perception across data domains and, crucially, whether their alignment depends on the discriminative or generative nature of the separation approach. We address these questions through a comprehensive evaluation of LASS quality assessment across representatives of both separation paradigms. We benchmark a broad set of reference-based and reference-free instrumental metrics on datasets that cover synthetic data with vs.\ real-world data without ground-truth sources, and datasets with simple labels vs.\ full captions as text prompts. We additionally conduct subjective listening experiments on subsets of all domains and analyze correlations between instrumental metrics and human perception, explicitly disentangling the effects of data domain and LASS model type.
Our analysis reveals that two small and low-complexity models rank best overall, and that a composite metric including both, reference-free and reference-based measures is recommended for all model paradigms as it has highest correlation with subjective results.
Upon paper acceptance, we will release the per-file instrumental metrics and subjective votes collected in our listening study for further study.
\end{abstract}

\begin{keywords}
Audio separation, metrics, human alignment, LASS, language-queried audio source separation
\end{keywords}

\vspace{-5pt}
\section{Introduction}
\vspace{-5pt}
In language-queried audio source separation (LASS) as introduced by Liu et al. \cite{Liu2022e}, methods are tasked with isolating specific sound sources in audio files according to a text prompt.
Recent methods can be broadly categorized into discriminative approaches, such as \texttt{AudioSep} \cite{Liu2024c} and \texttt{CLAPSep} \cite{Ma2024} and generative systems, such as \texttt{FlowSep} \cite{Yuan2025} and \texttt{SAM-Audio} \cite{Shi2025}.

The first metrics used in this field were distortion-based metrics \cite{Liu2022e, Liu2024c} such as scale-invariant signal-to-distortion rate (SISDR) \cite{Roux2019} and SISDR improvement (SISDRi), comparing the energy of a predicted audio to the energies of the distortion and the original mixture. As these don't work well for generative methods \cite{Yuan2025} and cannot be applied to real-world data where no reference is available \cite{Wang2026}, other metrics are used throughout the field. The Fréchet audio distance (FAD) metric \cite{Kilgour2019} compares distributional patterns of data embeddings, still requiring a reference dataset. The semantic CLAP metric \cite{Xiao2024a} is reference-free, utilizing an audio-text model to gauge the semantic similarity of the predicted audio to the prompt. The CLAPA metric \cite{Yuan2025} is a reference-based variant of CLAP which estimates the semantic similarity between the predicted audio and the reference.

Recently, Wang et al. \cite{Wang2026} proposed the neural network-based reference-free metric SAM-Audio judge (SAJ). They also perform subjective listening tests on a self-curated dataset, demonstrating strong correlation between their approach and human perception when compared to other reference-free options. However, it is not clear whether this strong correlation transfers to other data domains, and no distinction is made between different LASS methods. As incompatibilities between specific model types and metrics were discovered in the past \cite{Yuan2025, Shi2025, Wang2026}, this is a major open point.
Most recently, Li et al. \cite{Li2026} have evaluated eleven methods on a \textit{synthetic} dataset, using all commonly used metrics, and performing a subjective listening test. However, no correlations between metrics are considered. Jaffe and Burgoyne \cite{Jaffe2025} do correlate metrics with human perception, however, only for music data and with important metrics missing. %

In this work, we seek to address these open points by evaluating a number of LASS methods, representing both the discriminative and the generative group, on established \textit{synthetic and real-world} datasets, using a \textit{large set of metrics}. We also perform a subjective listening test on subsets of the synthetic and real-world data. Additionally, we analyze how \textit{correlations between metrics and subjective scores} change when switching data domains, and when switching LASS model types. Finally, the per-file instrumental metrics and votes of the subjective listening test will be published upon paper acceptance.

\vspace{-5pt}
\section{Experimental Setup}
\vspace{-5pt}
\subsection{Datasets}

Table \ref{tab:benchmarks} gives an overview of four evaluation datasets used in this work. In LASS datasets, an \textit{item} is a tuple containing a mixture audio file, a text prompt, and optionally---if references are available---a reference audio file. The ``\#files'' show how many unique audio mixture files are available, and ``Audio'' their cumulative duration.
Liu et al. \cite{Liu2024c} produce a synthetic evaluation dataset by mixing audio files from other datasets. From this evaluation dataset, we use two subsets, one being the AudioSep label dataset ($\MC{D}^\TAG{AL}$), using mixtures from AudioSet \cite{Gemmeke2017}, VGGSound \cite{Chen2020e}, ESC-50 \cite{Piczak2015}, and MUSIC \cite{Zhao2018c, Zhao2019b}, the other being the AudioSep caption dataset ($\MC{D}^\TAG{AC}$), comprising mixtures from AudioCaps \cite{Kim2019d} and Clotho v2 \cite{Drossos2020}. For the former, prompts are more or less detailed class labels, for the latter, prompts are natural language captions. The data for both datasets is public\footnote{\url{https://github.com/Audio-AGI/AudioSep}}.
SAM-Audio benchmark ($\MC{D}^\TAG{SA}$) was introduced by Shi et al. \cite{Shi2025}, consisting of subsets of AudioSet \cite{Gemmeke2017}, VGGSound \cite{Chen2020e}, MUSIC \cite{Zhao2018c, Zhao2019b}, MUSIC-AVQA \cite{Li2022}, AVSpeech \cite{Ephrat2018}, and CondensedMovies \cite{Bain2020}, with prompts being class labels. We gathered 98.5\% ($=807$) of items, due to unavailable youtube videos.
The DCASE real-world dataset ($\MC{D}^\TAG{DR}$) was curated with natural language captions as prompts and published as part of the DCASE Challenge 2024 task 9 evaluation set\cite{Liu2024b}.
These sets are chosen for their ease of reproducibility.

\begin{table}[t!]
    \tabcolsep=2.0pt
    \ninept
    \centering
    \caption{\textbf{Evaluation datasets} as present in this work.}
    \label{tab:benchmarks}\vspace*{-2mm}
    \begin{tabular}{l|llrrr}
    \toprule
         Dataset & Data type & Prompt type & \#items & \#files & Audio  \\
     \hline \stz
         $\MC{D}^\TAG{AL}$ & synthetic & label & 14,274 & 13,273 & 22.38 h \\
         $\MC{D}^\TAG{AC}$ & synthetic & caption & 10,045 & 10,024 & 45.84 h \\
         $\MC{D}^\TAG{SA}$ & real-world & label & 807 & 592 & 1.63 h \\
         $\MC{D}^\TAG{DR}$ & real-world & caption & 200 & 100 & 0.28 h \\
     \bottomrule
    \end{tabular}
\end{table}\vspace*{-2mm}

\subsection{LASS Methods}

Table \ref{tab:methods} shows the details of the language-queried audio source separation (LASS) models used in this work: \texttt{AudioSep} (\texttt{AS}) \cite{Liu2024c} and \texttt{CLAPSep} (\texttt{CS}) \cite{Ma2024} represent the discriminative paradigm, while \texttt{FlowSep} (\texttt{FS}) \cite{Yuan2025} and \texttt{SAM-Audio} with re-ranking (\texttt{SR}) \cite{Shi2025} the generative paradigm. \texttt{AudioSep-HIVE} \cite{Li2026} is a variant of \texttt{AudioSep}, trained on different data and claiming SOTA performance on some datasets. \texttt{SR} corresponds to the evaluation version in \cite{Shi2025} with the large topology, span prediction active, and where each inference output is the result of eight forward passes and re-ranking using SAJ \cite{Wang2026} and CLAP scores \cite{Xiao2024a} which are also two of our evaluation metrics. \texttt{SL} gives the values for just one forward pass with span prediction, instead of an entire \texttt{SR} inference. As is common in the field\cite{Liu2024c, Yuan2025, Ma2024, Shi2025, Wang2025, Li2026}, we perform inference of all comparison models without re-training or fine-tuning. We report the number of parameters (\#params), floating point operations per input second (FLOPS), and the real-time factor (RTF) of the audio processing components of the methods, notably excluding text encoding operations. FLOPS were gathered using \texttt{pytorch}'s \texttt{utils.flop\_counter.FlopCounterMode} over one inference. RTF was measured on a system with 4 cores from an AMD EPYC 7313 CPU, 32 GB RAM, and an A100 GPU with 80 GB of VRAM, by performing two warmup and eight measured inferences, each. Since \texttt{CS} and \texttt{FS} only support limited audio length, we segment their input to their respective context length with 1 s overlap, process the individual segments, and combine resulting predictions, with latter segments overwriting the overlaps. In Table \ref{tab:methods}, we see all three metrics, \#params, FLOPS, and RTF spanning orders of magnitude across the different methods.
Worth to note is the computational efficiency (FLOPS, RTF) of \texttt{CS} \cite{Ma2024} vs.\ \texttt{AS} \cite{Liu2024c}, although the latter is only about a third in size.
On the other end, \texttt{SR}'s calculation complexity blows up compared to \texttt{SL}, because of its eight forward passes and neural network-based re-ranking.

In Section \ref{sec:results}, we will also show results when treating the original mixture audio files as the predicted audio files, called no-processing (NOP) method, serving as a lower performance bound. Further, we show results when treating the reference audio files as the predicted audio files, called reference (REF) method, serving as an upper bound, only applicable to the synthetic $\MC{D}^\TAG{AL}$ and $\MC{D}^\TAG{AC}$ data.

\subsection{Instrumental Metrics}
\label{subsec:instr_metrics}
Most metrics are computed per predicted file, with the corresponding dataset metric being the average of the individual files' metrics. Let $y(n)$ be a mixture audio sequence, $\overline{x}(n)$ a reference audio, $x(n)$ a predicted audio, $\VT{c}$ a text prompt. The audio sequences all have the same length and can be denoted as vectors $\VT{y}$, $\VT{\overline{x}}$, and $\VT{x}$, too.

We report the common distortion-based metrics
$\MRM{SI}\text{-}\MRM{SDR}$
and $\MRM{SI}\text{-}\MRM{SDRi}$
\cite{Roux2019} and
follow Shi et al. \cite{Shi2025} in utilizing the LAION-CLAP model \cite{Wu2024} $\VT{f}(\cdot)$ which produces unit-length embeddings for audio and text in a shared $512$-dimensional space to calculate
$
    \MRM{CLAP} = \VT{f}\bigl(\VT{x}\bigr)^\top \VT{f}\bigl(\VT{c}\bigr) \label{eq:clap}
$
and
$\MRM{CLAPA} = \VT{f}\bigl(\VT{x}\bigr)^\top \VT{f}\bigl(\VT{\overline{x}}\bigr)$ \text{.} \label{eq:CLAPA}
If audios exceed LAION-CLAP's audio encoder's context length of 10 s, we segment the audio into non-overlapping segments, produce one embedding per segment, produce a metric per segment and average the metrics to calculate a file metric, weighted by how much of each segment is actual signal and how much is zero-padding. For the Kullback-Leibler divergence (KL), we utilize Liu et al.'s code \texttt{AudioLDM-eval} \cite{Liu2023b}.

The SAJ model \cite{Wang2026} takes as input a triplet of audio mixture $\VT{y}$, prompt $\VT{c}$, and predicted audio $\VT{x}$, to produce a number of outputs. As in the original work \cite{Wang2026}, we use its ``overall'' score as the definitive performance metric.
Following Wang et al. \cite{Wang2026}, we also report the Audiobox-aesthetic model's \cite{Tjandra2025} production-complexity score (AES-PC) which predicts the number of audio components in a given recording to compare the mixture audio with the predicted audio as $\MRM{AES}=\MRM{AES}\text{-}\MRM{PC}\bigl(\VT{y}\bigr)-\MRM{AES}\text{-}\MRM{PC}\bigl(\VT{x}\bigr)$.

The FAD metric is the only probed metric calculated without averaging over an entire dataset. All predicted and reference audio files are embedded by \texttt{PANNs-WGM-Logmel} \cite{Kong2020}, shown to align best with human perception in an FAD context by Tailleur et al. \cite{Tailleur2024}. On these embedding sets, the FAD is calculated \cite{Kilgour2019}.

\begin{table}[t!]
    \centering
    \tabcolsep=2.0pt
    \ninept
    \caption{\textbf{LASS Methods} used in this work.}
    \label{tab:methods}\vspace*{-2mm}
    \begin{tabular}{l|lrrr}
    \toprule
        Method & Paradigm & \#params & FLOPS & RTF \\
    \hline \stz
        \texttt{AS} \cite{Liu2024c} / \texttt{AH} \cite{Li2026} & discriminative & 39 M & 49.2 G & 0.006 \\
        \texttt{CS} \cite{Ma2024} & discriminative & 117 M & 6.9 G & 0.004 \\
        \texttt{FS} \cite{Yuan2025} & generative & 335 M & 463.5 G & 0.123 \\
        \texttt{SL} \cite{Shi2025} & generative & 4,677 M & 4,658.5 G & 0.345 \\
        \texttt{SR} \cite{Shi2025} & generative & 6,369 M & 37,038.1 G & 2.600 \\
    \bottomrule
    \end{tabular}
\end{table}\vspace*{-2mm}

\begin{table*}[t!]
    \tabcolsep=0.5pt
    \centering
    \caption{\textbf{Instrumental} and \textbf{subjective} results with 95\% confidence intervals. Best per column and segment \textbf{bold}, second best \underline{underlined}.}
    \label{tab:results-pure}\vspace*{-2mm}
    \begin{tabular}{cl|rrrrr|rrr|rr|r}
    \toprule
    & & \multicolumn{5}{c|}{Instrumental reference-based} & \multicolumn{3}{c|}{Instrumental reference-free} & \multicolumn{2}{c|}{Subjective (on $\tilde{\MC{D}}^{(\cdot)}$)} & \multirow{2}{*}{\makecell[l]{Avg.\\ rank $\downarrow$}} \\
         Data & Method & \makecell[r]{SISDR $\uparrow$} & \makecell[r]{SISDRi $\uparrow$} & \makecell[r]{CLAPA $\uparrow$} & \makecell[r]{KL $\downarrow$} & \makecell[r]{FAD $\downarrow$} & \makecell[r]{CLAP $\uparrow$} & \makecell[r]{SAJ $\uparrow$} & \makecell[r]{AES $\uparrow$} & \makecell[r]{ALS $\uparrow$} & \makecell[r]{GLS $\uparrow$} & \\
         \hline \stz

         \multirow{8}{*}{\rotatebox{0}{$\MC{D}^\TAG{AL}$}}& \texttt{AS} \cite{Liu2024c} & $\bm{7.47}^{\pm 0.15}$ & $\bm{7.39}^{\pm 0.15}$ & $\bm{0.788}^{\pm 0.003}$ & $\bm{0.570}^{\pm 0.017}$ & $\bm{5.46}$ & $\bm{0.322}^{\pm 0.003}$ & $\underline{3.58}^{\pm 0.02}$ & $0.91^{\pm 0.02}$ & $\underline{4.12}^{\pm 0.23}$ & $\underline{4.08}^{\pm 0.24}$ & $\bm{1.5}$ \\
         & \texttt{AH} \cite{Li2026} & $3.40^{\pm 0.14}$ & $3.32^{\pm 0.14}$ & $0.691^{\pm 0.004}$ & $0.994^{\pm 0.024}$ & $9.62$ & $0.298^{\pm 0.003}$ & $3.04^{\pm 0.02}$ & $0.52^{\pm 0.01}$ & $3.92^{\pm 0.26}$ & $3.85^{\pm 0.28}$ & $4.0$ \\
         & \texttt{CS} \cite{Ma2024} & $\underline{4.82}^{\pm 0.16}$ & $\underline{4.74}^{\pm 0.17}$ & $\underline{0.719}^{\pm 0.004}$ & $\underline{0.946}^{\pm 0.025}$ & $\underline{8.14}$ & $0.302^{\pm 0.003}$ & $3.34^{\pm 0.02}$ & $0.85^{\pm 0.02}$ & $4.11^{\pm 0.20}$ & $4.07^{\pm 0.21}$ & $\underline{2.7}$ \\
         & \texttt{FS} \cite{Yuan2025} & $-34.59^{\pm 0.21}$ & $-34.67^{\pm 0.22}$ & $0.580^{\pm 0.004}$ & $1.641^{\pm 0.033}$ & $15.33$ & $0.200^{\pm 0.003}$ & $2.56^{\pm 0.02}$ & $0.61^{\pm 0.01}$ & $3.56^{\pm 0.33}$ & $3.47^{\pm 0.33}$ & $5.7$ \\
         & \texttt{SL} \cite{Shi2025} & $-13.92^{\pm 0.39}$ & $-14.00^{\pm 0.39}$ & $0.479^{\pm 0.006}$ & $2.280^{\pm 0.039}$ & $13.62$ & $0.204^{\pm 0.004}$ & $3.48^{\pm 0.03}$ & $\bm{1.84}^{\pm 0.02}$ & $3.92^{\pm 0.38}$ & $3.89^{\pm 0.39}$ & $4.4$ \\
         & \texttt{SR} \cite{Shi2025} & $-4.60^{\pm 0.29}$ & $-4.68^{\pm 0.29}$ & $0.616^{\pm 0.005}$ & $1.334^{\pm 0.030}$ & $11.30$ & $\underline{0.319}^{\pm 0.003}$ & $\bm{4.45}^{\pm 0.01}$ & $\underline{1.74}^{\pm 0.02}$ & $\bm{4.41}^{\pm 0.24}$ & $\bm{4.40}^{\pm 0.24}$ & $\underline{2.7}$ \\
         & \greycell REF & \greycell $96.30^{\pm 0.15}$ & \greycell $96.22^{\pm 0.15}$ & \greycell $1.000^{\pm 0.000}$ & \greycell $0.000^{\pm 0.000}$ & \greycell $0.00$ & \greycell $0.339^{\pm 0.003}$ & \greycell $3.95^{\pm 0.02}$ & \greycell $1.09^{\pm 0.02}$ & \greycell $4.35^{\pm 0.24}$ & \greycell $4.34^{\pm 0.25}$ & \greycell --- \\
         & \greycell NOP & \greycell $0.08^{\pm 0.11}$ & \greycell $0.00^{\pm 0.00}$ & \greycell $0.640^{\pm 0.003}$ & \greycell $1.665^{\pm 0.032}$ & \greycell $14.27$ & \greycell $0.233^{\pm 0.003}$ & \greycell $1.42^{\pm 0.01}$ & \greycell $0.00^{\pm 0.00}$ & \greycell --- & \greycell --- & \greycell --- \\
         \hline \stz

         \multirow{8}{*}{\rotatebox{0}{$\MC{D}^\TAG{AC}$}}& \texttt{AS} \cite{Liu2024c} & $\underline{6.16}^{\pm 0.12}$ & $\underline{6.10}^{\pm 0.13}$ & $\bm{0.747}^{\pm 0.003}$ & $\bm{0.745}^{\pm 0.020}$ & $\bm{6.70}$ & $\bm{0.496}^{\pm 0.003}$ & $\underline{3.30}^{\pm 0.02}$ & $0.58^{\pm 0.01}$ & $\underline{4.12}^{\pm 0.16}$ & $\underline{4.09}^{\pm 0.17}$ & $\underline{1.9}$ \\
         & \texttt{AH} \cite{Li2026} & $0.71^{\pm 0.13}$ & $0.66^{\pm 0.13}$ & $0.570^{\pm 0.004}$ & $1.436^{\pm 0.029}$ & $13.49$ & $0.402^{\pm 0.003}$ & $2.78^{\pm 0.02}$ & $0.30^{\pm 0.01}$ & $3.85^{\pm 0.17}$ & $3.81^{\pm 0.18}$ & $4.1$ \\
         & \texttt{CS} \cite{Ma2024} & $\bm{6.66}^{\pm 0.13}$ & $\bm{6.61}^{\pm 0.14}$ & $\underline{0.745}^{\pm 0.003}$ & $\underline{0.747}^{\pm 0.020}$ & $\underline{7.55}$ & $\underline{0.479}^{\pm 0.003}$ & $\underline{3.30}^{\pm 0.02}$ & $0.73^{\pm 0.01}$ & $\bm{4.15}^{\pm 0.15}$ & $\bm{4.13}^{\pm 0.15}$ & $\bm{1.8}$ \\
         & \texttt{FS} \cite{Yuan2025} & $-39.49^{\pm 0.25}$ & $-39.54^{\pm 0.25}$ & $0.592^{\pm 0.004}$ & $1.135^{\pm 0.027}$ & $12.61$ & $0.403^{\pm 0.003}$ & $2.97^{\pm 0.02}$ & $0.59^{\pm 0.01}$ & $3.85^{\pm 0.18}$ & $3.82^{\pm 0.19}$ & $3.9$ \\
         & \texttt{SL} \cite{Shi2025} & $-19.17^{\pm 0.42}$ & $-19.22^{\pm 0.42}$ & $0.346^{\pm 0.006}$ & $2.978^{\pm 0.046}$ & $26.62$ & $0.243^{\pm 0.004}$ & $2.82^{\pm 0.03}$ & $\bm{1.63}^{\pm 0.02}$ & $3.43^{\pm 0.32}$ & $3.36^{\pm 0.34}$ & $5.2$ \\
         & \texttt{SR} \cite{Shi2025} & $-10.73^{\pm 0.34}$ & $-10.78^{\pm 0.34}$ & $0.506^{\pm 0.006}$ & $2.050^{\pm 0.041}$ & $17.93$ & $0.362^{\pm 0.004}$ & $\bm{3.71}^{\pm 0.02}$ & $\underline{1.41}^{\pm 0.02}$ & $3.79^{\pm 0.28}$ & $3.72^{\pm 0.31}$ & $4.1$ \\
         & \greycell REF & \greycell $99.49^{\pm 0.13}$ & \greycell $99.43^{\pm 0.14}$ & \greycell $1.000^{\pm 0.000}$ & \greycell $0.000^{\pm 0.000}$ & \greycell $0.00$ & \greycell $0.533^{\pm 0.003}$ & \greycell $3.66^{\pm 0.02}$ & \greycell $0.80^{\pm 0.01}$ & \greycell $4.38^{\pm 0.12}$ & \greycell $4.37^{\pm 0.12}$ & \greycell --- \\
         & \greycell NOP & \greycell $0.05^{\pm 0.04}$ & \greycell $0.00^{\pm 0.00}$ & \greycell $0.597^{\pm 0.004}$ & \greycell $1.701^{\pm 0.033}$ & \greycell $11.96$ & \greycell $0.384^{\pm 0.003}$ & \greycell $1.55^{\pm 0.01}$ & \greycell $0.00^{\pm 0.00}$ & \greycell --- & \greycell --- & \greycell --- \\
         \hline \stz

         \multirow{7}{*}{\rotatebox{0}{$\MC{D}^\TAG{SA}$}}& \texttt{AS} \cite{Liu2024c} & --- & --- & --- & --- & --- & $\underline{0.319}^{\pm 0.012}$ & $2.67^{\pm 0.07}$ & $0.54^{\pm 0.06}$ & $3.79^{\pm 0.24}$ & $3.70^{\pm 0.26}$ & $3.2$ \\
         & \texttt{AH} \cite{Li2026} & --- & --- & --- & --- & --- & $0.276^{\pm 0.012}$ & $2.31^{\pm 0.07}$ & $0.20^{\pm 0.04}$ & $3.68^{\pm 0.24}$ & $3.57^{\pm 0.26}$ & $5.0$ \\
         & \texttt{CS} \cite{Ma2024} & --- & --- & --- & --- & --- & $0.306^{\pm 0.012}$ & $2.72^{\pm 0.07}$ & $0.56^{\pm 0.06}$ & $3.74^{\pm 0.20}$ & $3.65^{\pm 0.22}$ & $3.4$ \\
         & \texttt{FS} \cite{Yuan2025} & --- & --- & --- & --- & --- & $0.219^{\pm 0.011}$ & $2.09^{\pm 0.07}$ & $0.43^{\pm 0.05}$ & $3.42^{\pm 0.28}$ & $3.32^{\pm 0.29}$ & $5.8$ \\
         & \texttt{SL} \cite{Shi2025} & --- & --- & --- & --- & --- & $0.232^{\pm 0.014}$ & $\underline{3.52}^{\pm 0.11}$ & $\bm{2.03}^{\pm 0.09}$ & $\underline{4.08}^{\pm 0.28}$ & $\underline{4.03}^{\pm 0.31}$ & $\underline{2.4}$ \\
         & \texttt{SR} \cite{Shi2025} & --- & --- & --- & --- & --- & $\bm{0.332}^{\pm 0.011}$ & $\bm{4.36}^{\pm 0.06}$ & $\underline{1.85}^{\pm 0.08}$ & $\bm{4.56}^{\pm 0.14}$ & $\bm{4.56}^{\pm 0.14}$ & $\bm{1.2}$ \\
         & \greycell NOP & \greycell --- & \greycell --- & \greycell --- & \greycell --- & \greycell --- & \greycell $0.242^{\pm 0.012}$ & \greycell $1.31^{\pm 0.02}$ & \greycell $0.00^{\pm 0.00}$ & \greycell --- & \greycell --- & \greycell --- \\
         \hline \stz

         \multirow{7}{*}{\rotatebox{0}{$\MC{D}^\TAG{DR}$}}& \texttt{AS} \cite{Liu2024c} & --- & --- & --- & --- & --- & $\underline{0.452}^{\pm 0.019}$ & $2.87^{\pm 0.14}$ & $0.43^{\pm 0.07}$ & $4.09^{\pm 0.17}$ & $4.06^{\pm 0.17}$ & $3.2$ \\
         & \texttt{AH} \cite{Li2026} & --- & --- & --- & --- & --- & $0.422^{\pm 0.020}$ & $2.33^{\pm 0.12}$ & $0.22^{\pm 0.05}$ & $3.98^{\pm 0.12}$ & $3.92^{\pm 0.13}$ & $5.2$ \\
         & \texttt{CS} \cite{Ma2024} & --- & --- & --- & --- & --- & $0.450^{\pm 0.020}$ & $2.85^{\pm 0.15}$ & $0.45^{\pm 0.07}$ & $\underline{4.13}^{\pm 0.18}$ & $\underline{4.09}^{\pm 0.19}$ & $\underline{3.0}$ \\
         & \texttt{FS} \cite{Yuan2025} & --- & --- & --- & --- & --- & $\bm{0.466}^{\pm 0.019}$ & $\underline{3.12}^{\pm 0.15}$ & $0.57^{\pm 0.10}$ & $\bm{4.17}^{\pm 0.16}$ & $\bm{4.14}^{\pm 0.16}$ & $\bm{1.6}$ \\
         & \texttt{SL} \cite{Shi2025} & --- & --- & --- & --- & --- & $0.293^{\pm 0.027}$ & $2.73^{\pm 0.21}$ & $\bm{1.42}^{\pm 0.13}$ & $3.73^{\pm 0.30}$ & $3.64^{\pm 0.35}$ & $4.8$ \\
         & \texttt{SR} \cite{Shi2025} & --- & --- & --- & --- & --- & $0.408^{\pm 0.024}$ & $\bm{3.92}^{\pm 0.15}$ & $\underline{1.26}^{\pm 0.12}$ & $4.09^{\pm 0.26}$ & $4.06^{\pm 0.28}$ & $3.2$ \\
         & \greycell NOP & \greycell --- & \greycell --- & \greycell --- & \greycell --- & \greycell --- & \greycell $0.418^{\pm 0.021}$ & \greycell $1.63^{\pm 0.10}$ & \greycell $0.00^{\pm 0.00}$ & \greycell --- & \greycell --- & \greycell --- \\
         \bottomrule
    \end{tabular}
\end{table*}

\subsection{Subjective Listening Test}
\label{subsec:slt}

We follow the subjective listening test setup of the DCASE Challenge 2024 task 9 \cite{DCASEChallenge2024a}.
Instead of OVL, however, we introduce a \textit{separation quality (SQY)}, which allows to prevent OVL's confusion between a quality scale and a categorical detectability. Scores are gathered for each predicted audio file independently. Subjects are asked to provide a separation quality $\MRM{SQY}\in\{1,2,...,5\}$, capturing the amount of target distortions and non-target sounds, and a relevance $\MRM{REL}\in\{1,2,...,5\}$, capturing to what extent the predicted audio's content matches the prompt.
For each predicted audio file with index $f$, its separation quality $\MRM{SQY}_f$ and relevance $\MRM{REL}_f$ are the average over the corresponding votes of the individual listeners. In the DCASE Challenge, $\MRM{OVL}_f$ and $\MRM{REL}_f$ are averaged over all $F$ files to produce an arithmetic mean listening score $\MRM{ALS} = \frac{1}{F}\sum_f\MRM{ALS}_f=\frac{1}{2F}\sum_f (\MRM{OVL}_f+\MRM{REL}_f)$.
This means that predicted audio files which perform well on one score, e.g., $\MRM{REL}_f=5$, and poor on the other, $\MRM{OVL}_f=1$, still receive an ``average'' performance score, $\MRM{ALS}_f=3$.
Instead, we define a geometric mean listening score
\begin{equation}
    \MRM{GLS}=\frac{1}{F}\sum_f \sqrt{(\MRM{SQY}_f\textcolor{black}{-1})(\MRM{REL}_f\textcolor{black}{-1})}\textcolor{black}{+1} \in [1,5] \text{,} \label{eq:gls}
\end{equation}
whereby a poor performance \textit{in either score} carries over to GLS. We also report ALS with $SQY_f$ instead of $OVL_f$.

\begin{table*}[t!]
    \microtypecontext{tracking=tighttable}
    \textls
    \ninept
    \tabcolsep=0.7pt
    \centering
    \caption{\textbf{Spearman's rank correlation} coefficients (SRCC) and \textbf{Pearson correlation} coefficients (PCC) between the geometric mean listening scores (GLS) and instrumental metrics. Best SRCC and PCC per row are \textbf{bold}, second best \underline{underlined}, third best \uwave{wavy underlined}.}
    \label{tab:results-spearmans}
    \begin{tabular}{cl|rrrr|rrr|rr||rrrr|rrr|rr}
    \toprule
    \multirow{2}{*}{\rotatebox{90}{Data}} & & \multicolumn{9}{c||}{SRCC $\uparrow$} & \multicolumn{9}{c}{PCC $\uparrow$} \\
          & \textls{Method} & \textls{SISDR} & \textls{SISDRi} & \textls{CLAPA} & \textls{KL} & \textls{CLAP} & \textls{SAJ} & \textls{AES} & \textls{SAR} & \textls{SARA} & \textls{SISDR} & \textls{SISDRi} & \textls{CLAPA} & \textls{KL} & \textls{CLAP} & \textls{SAJ} & \textls{AES} & \textls{SAR} & \textls{SARA} \\
         \hline
         \multirow{8}{*}[-0.5pt]{\rotatebox{90}{\makecell{$\tilde{\MC{D}}^\TAG{AL}$}}}& \texttt{AS} \cite{Liu2024c} & $0.49$ & \uwave{$0.54$} & $0.12$ & $-0.04$ & $0.10$ & $\bm{0.65}$ & $-0.17$ & $0.44$ & $\underline{0.55}$ & $0.32$ & $0.32$ & $0.07$ & $0.09$ & $0.29$ & $\underline{0.56}$ & $-0.32$ & $\bm{0.59}$ & \uwave{$0.49$} \\
         & \texttt{AH} \cite{Li2026} & $0.26$ & $0.30$ & \uwave{$0.59$} & $-0.63$ & $0.51$ & $0.43$ & $0.29$ & $\underline{0.59}$ & $\bm{0.65}$ & $0.21$ & $0.24$ & \uwave{$0.56$} & $-0.50$ & $0.54$ & $0.53$ & $0.20$ & $\underline{0.67}$ & $\bm{0.69}$ \\
         & \texttt{CS} \cite{Ma2024} & $0.41$ & $0.33$ & $0.31$ & $-0.26$ & $0.33$ & \uwave{$0.45$} & $-0.06$ & $\underline{0.58}$ & $\bm{0.64}$ & \uwave{$0.49$} & $0.43$ & $0.45$ & $-0.50$ & $0.39$ & $0.31$ & $-0.05$ & $\underline{0.49}$ & $\bm{0.52}$ \\
         & \texttt{FS} \cite{Yuan2025} & $0.00$ & $0.02$ & $0.67$ & $-0.63$ & $0.57$ & \uwave{$0.71$} & $0.36$ & $\underline{0.74}$ & $\bm{0.88}$ & $-0.03$ & $-0.03$ & \uwave{$0.72$} & $-0.65$ & $0.59$ & $0.69$ & $0.25$ & $\underline{0.76}$ & $\bm{0.85}$ \\
         & \texttt{SL} \cite{Shi2025} & $0.46$ & $0.46$ & $0.66$ & $-0.64$ & $0.61$ & \uwave{$0.70$} & $-0.34$ & $\underline{0.73}$ & $\bm{0.78}$ & $0.57$ & $0.58$ & $0.71$ & $-0.69$ & $0.70$ & $\bm{0.93}$ & $-0.46$ & $\underline{0.91}$ & \uwave{$0.89$} \\
         & \texttt{SR} \cite{Shi2025} & $0.14$ & $0.15$ & \uwave{$0.27$} & $-0.17$ & $0.22$ & $0.23$ & $-0.14$ & $\underline{0.31}$ & $\bm{0.38}$ & $0.12$ & $0.10$ & \uwave{$0.51$} & $-0.29$ & $0.50$ & $0.45$ & $-0.42$ & $\underline{0.59}$ & $\bm{0.65}$ \\
         & \greycell Ref & \greycell \uwave{$0.25$} & \greycell $0.22$ & \greycell $0.15$ & \greycell $0.11$ & \greycell $0.13$ & \greycell $\bm{0.54}$ & \greycell $0.16$ & \greycell $\underline{0.46}$ & \greycell $\bm{0.54}$ & \greycell $0.20$ & \greycell $0.18$ & \greycell $0.20$ & \greycell $0.24$ & \greycell \uwave{$0.34$} & \greycell $\underline{0.56}$ & \greycell $-0.15$ & \greycell $\bm{0.61}$ & \greycell $\underline{0.56}$ \\
         \cline{2-20}
         & Pooled & $0.33$ & $0.33$ & $0.45$ & $-0.41$ & $0.46$ & \uwave{$0.69$} & $0.10$ & $\underline{0.71}$ & $\bm{0.72}$ & $0.37$ & $0.37$ & $0.56$ & $-0.53$ & $0.56$ & \uwave{$0.69$} & $-0.06$ & $\underline{0.76}$ & $\bm{0.77}$ \\
         \hline
         \multirow{8}{*}[-0.5pt]{\rotatebox{90}{\makecell{$\tilde{\MC{D}}^\TAG{AC}$}}} & \texttt{AS} \cite{Liu2024c} & $0.45$ & $0.45$ & $0.21$ & $-0.34$ & $0.04$ & $\underline{0.50}$ & $0.17$ & \uwave{$0.45$} & $\bm{0.52}$ & $\underline{0.56}$ & $\bm{0.56}$ & $0.33$ & $-0.45$ & $0.06$ & $0.45$ & $0.20$ & $0.42$ & \uwave{$0.54$} \\
         & \texttt{AH} \cite{Li2026} & $0.29$ & $0.30$ & $0.48$ & $-0.40$ & $0.18$ & $\underline{0.77}$ & $0.45$ & \uwave{$0.71$} & $\bm{0.79}$ & $0.31$ & $0.31$ & $0.45$ & $-0.38$ & $0.19$ & $\underline{0.75}$ & $0.47$ & \uwave{$0.69$} & $\bm{0.77}$ \\
         & \texttt{CS} \cite{Ma2024} & $\underline{0.53}$ & \uwave{$0.53$} & $0.43$ & $0.16$ & $0.16$ & $0.50$ & $0.41$ & $0.51$ & $\bm{0.65}$ & $\underline{0.61}$ & $\bm{0.61}$ & $0.51$ & $-0.21$ & $0.18$ & $0.32$ & $0.28$ & $0.37$ & \uwave{$0.56$} \\
         & \texttt{FS} \cite{Yuan2025} & $0.32$ & $0.32$ & $0.48$ & $-0.37$ & $0.22$ & \uwave{$0.52$} & $\underline{0.53}$ & $0.46$ & $\bm{0.63}$ & $0.25$ & $0.25$ & $0.46$ & $-0.41$ & $0.19$ & $\underline{0.54}$ & $0.42$ & \uwave{$0.49$} & $\bm{0.61}$ \\
         & \texttt{SL} \cite{Shi2025} & $0.75$ & $0.75$ & $\underline{0.82}$ & $-0.79$ & $0.70$ & $0.72$ & $-0.48$ & \uwave{$0.82$} & $\bm{0.86}$ & $0.73$ & $0.73$ & $\underline{0.81}$ & $-0.80$ & $0.68$ & $0.69$ & $-0.45$ & \uwave{$0.80$} & $\bm{0.84}$ \\
         & \texttt{SR} \cite{Shi2025} & $0.67$ & $0.67$ & $\bm{0.76}$ & $-0.64$ & \uwave{$0.69$} & $0.36$ & $-0.11$ & $0.59$ & $\underline{0.69}$ & \uwave{$0.79$} & $\underline{0.79}$ & $\bm{0.82}$ & $-0.75$ & $0.73$ & $0.38$ & $-0.20$ & $0.63$ & $0.73$ \\
         & \greycell Ref & \greycell $-0.12$ & \greycell $-0.12$ & \greycell $0.15$ & \greycell $-0.16$ & \greycell $-0.09$ & \greycell $\bm{0.34}$ & \greycell $\underline{0.17}$ & \greycell \uwave{$0.17$} & \greycell $\bm{0.34}$ & \greycell $-0.09$ & \greycell $-0.09$ & \greycell $0.09$ & \greycell $-0.24$ & \greycell $-0.22$ & \greycell $\bm{0.41}$ & \greycell \uwave{$0.13$} & \greycell $\underline{0.23}$ & \greycell $\bm{0.41}$ \\
         \cline{2-20}
         & Pooled & $0.51$ & $0.51$ & \uwave{$0.62$} & $-0.49$ & $0.42$ & $0.56$ & $0.05$ & $\underline{0.64}$ & $\bm{0.75}$ & $0.52$ & $0.52$ & $\underline{0.72}$ & $-0.68$ & $0.52$ & $0.53$ & $-0.17$ & \uwave{$0.67$} & $\bm{0.77}$ \\
         \hline
         \multirow{7}{*}[-0.5pt]{\rotatebox{90}{\makecell{$\tilde{\MC{D}}^\TAG{SA}$}}}& \texttt{AS} \cite{Liu2024c} & --- & --- & --- & --- & $0.13$ & $\underline{0.36}$ & \uwave{$0.16$} & $\bm{0.39}$ & $\bm{0.39}$ & --- & --- & --- & --- & \uwave{$0.18$} & $\bm{0.43}$ & $0.05$ & $\underline{0.40}$ & $\underline{0.40}$ \\
         & \texttt{AH} \cite{Li2026} & --- & --- & --- & --- & $0.30$ & $\underline{0.49}$ & \uwave{$0.43$} & $\bm{0.51}$ & $\bm{0.51}$ & --- & --- & --- & --- & $0.30$ & $\underline{0.50}$ & \uwave{$0.42$} & $\bm{0.54}$ & $\bm{0.54}$ \\
         & \texttt{CS} \cite{Ma2024} & --- & --- & --- & --- & $\underline{0.34}$ & \uwave{$0.28$} & $0.26$ & $\bm{0.45}$ & $\bm{0.45}$ & --- & --- & --- & --- & \uwave{$0.34$} & $\underline{0.36}$ & $0.33$ & $\bm{0.44}$ & $\bm{0.44}$ \\
         & \texttt{FS} \cite{Yuan2025} & --- & --- & --- & --- & $\underline{0.27}$ & \uwave{$0.24$} & $-0.10$ & $\bm{0.37}$ & $\bm{0.37}$ & --- & --- & --- & --- & $\underline{0.37}$ & \uwave{$0.33$} & $0.01$ & $\bm{0.40}$ & $\bm{0.40}$ \\
         & \texttt{SL} \cite{Shi2025} & --- & --- & --- & --- & $\bm{0.72}$ & \uwave{$0.50$} & $-0.06$ & $\underline{0.66}$ & $\underline{0.66}$ & --- & --- & --- & --- & \uwave{$0.82$} & $\underline{0.83}$ & $-0.13$ & $\bm{0.87}$ & $\bm{0.87}$ \\
         & \texttt{SR} \cite{Shi2025} & --- & --- & --- & --- & $\bm{0.52}$ & $-0.05$ & \uwave{$0.24$} & $\underline{0.34}$ & $\underline{0.34}$ & --- & --- & --- & --- & $\underline{0.62}$ & \uwave{$0.48$} & $0.14$ & $\bm{0.66}$ & $\bm{0.66}$ \\
         \cline{2-20}
         & Pooled & --- & --- & --- & --- & \uwave{$0.43$} & $\underline{0.65}$ & $0.37$ & $\bm{0.69}$ & $\bm{0.69}$ & --- & --- & --- & --- & \uwave{$0.45$} & $\underline{0.67}$ & $0.31$ & $\bm{0.69}$ & $\bm{0.69}$ \\
         \hline
         \multirow{7}{*}[-0.5pt]{\rotatebox{90}{\makecell{$\tilde{\MC{D}}^\TAG{DR}$}}}& \texttt{AS} \cite{Liu2024c} & --- & --- & --- & --- & $\bm{0.29}$ & $0.09$ & \uwave{$0.23$} & $\underline{0.27}$ & $\underline{0.27}$ & --- & --- & --- & --- & $\bm{0.48}$ & $-0.01$ & \uwave{$0.10$} & $\underline{0.26}$ & $\underline{0.26}$ \\
         & \texttt{AH} \cite{Li2026} & --- & --- & --- & --- & $\underline{0.27}$ & $0.04$ & $\bm{0.33}$ & \uwave{$0.24$} & \uwave{$0.24$} & --- & --- & --- & --- & $\bm{0.41}$ & $0.09$ & \uwave{$0.16$} & $\underline{0.31}$ & $\underline{0.31}$ \\
         & \texttt{CS} \cite{Ma2024} & --- & --- & --- & --- & \uwave{$0.48$} & $\underline{0.55}$ & $0.29$ & $\bm{0.66}$ & $\bm{0.66}$ & --- & --- & --- & --- & $\underline{0.49}$ & \uwave{$0.46$} & $0.28$ & $\bm{0.58}$ & $\bm{0.58}$ \\
         & \texttt{FS} \cite{Yuan2025} & --- & --- & --- & --- & $\underline{0.39}$ & \uwave{$0.27$} & $0.24$ & $\bm{0.48}$ & $\bm{0.48}$ & --- & --- & --- & --- & $\bm{0.48}$ & $0.23$ & \uwave{$0.34$} & $\underline{0.42}$ & $\underline{0.42}$ \\
         & \texttt{SL} \cite{Shi2025} & --- & --- & --- & --- & \uwave{$0.79$} & $\bm{0.85}$ & $-0.15$ & $\underline{0.82}$ & $\underline{0.82}$ & --- & --- & --- & --- & \uwave{$0.68$} & $\underline{0.80}$ & $-0.13$ & $\bm{0.82}$ & $\bm{0.82}$ \\
         & \texttt{SR} \cite{Shi2025} & --- & --- & --- & --- & $\underline{0.58}$ & \uwave{$0.51$} & $0.18$ & $\bm{0.65}$ & $\bm{0.65}$ & --- & --- & --- & --- & $\bm{0.70}$ & \uwave{$0.49$} & $0.07$ & $\underline{0.68}$ & $\underline{0.68}$ \\
         \cline{2-20}
         & Pooled & --- & --- & --- & --- & $\underline{0.51}$ & \uwave{$0.48$} & $0.15$ & $\bm{0.61}$ & $\bm{0.61}$ & --- & --- & --- & --- & $\underline{0.61}$ & \uwave{$0.46$} & $-0.02$ & $\bm{0.64}$ & $\bm{0.64}$ \\
         \bottomrule
    \end{tabular}\vspace*{-3mm}
\end{table*}

For the subjective listening test, we utilize a subset $\tilde{\MC{D}}$ of each evaluation dataset $\MC{D}$ in Table \ref{tab:benchmarks}, each $\tilde{\MC{D}}$ consisting of 30 items. Each unique mixture audio file appears at most once, and such that the rank order of all methods is the same on the subset $\tilde{\MC{D}}$, as on the original dataset $\MC{D}$ (Table \ref{tab:results-pure}, segments), for all  metrics (Table \ref{tab:results-pure}, columns) excluding the subjective metrics and FAD. This kind of sub-sampling has already been used by Zhang et al. \cite{Zhang2025}. For each cell in Table \ref{tab:results-pure}, we construct density histograms of the underlying file-wise metrics by binning each value range into 10 equally sized bins and using Lidstone smoothing with a pseudocount of $0.5$. We refine the $\tilde{\MC{D}}$ by producing corresponding histograms and reducing the average KL divergence between these and the full sets $\MC{D}$'s histograms, via a greedy search, while keeping the rank order intact. Our 30 item reduced sets $\tilde{\MC{D}}$ have half the average KL divergence and a lower average Wasserstein distance to the respective full sets $\MC{D}$ when compared to the random sampling of 50 item reduced sets (averaged over 50 such samplings), as done in previous work \cite{Yuan2025}. As Yuan et al. \cite{Yuan2025}, we gather 10 ratings per predicted file on the \texttt{Prolific} platform where paid crowdworkers perform tasks as instructed. For each predicted audio file, the original mixture audio file and the text prompt are given as context. Available references not in $\tilde{\MC{D}}$ and synthesized noise are used as gold samples that \textit{must} receive high or low scores, respectively. Trapping questions contain audios with spoken instructions to choose specific categories. We achieve inter-class correlation (ICC) with 95\% confidence intervals of ICC(1,10) $=0.81^{\pm 0.02}$ for SQY, and $0.83^{\pm 0.02}$ for REL, indicative of ``good reliability''  \cite{Koo2016}.

\section{Results and Discussion}
\label{sec:results}
Each segment in Table \ref{tab:results-pure} shows results of all methods for a particular dataset, with the metrics being grouped into reference-based instrumental, reference-free instrumental, and subjective metrics. Each cell is the average of the dataset's per-item metrics with its 95\% confidence interval, except in the FAD column where the metrics are naturally calculated over all items (cf. Section \ref{subsec:instr_metrics}). We follow the URGENT series of challenges \cite{Zhang2024, Sach2026} in computing an overall average rank, mixed instrumental and subjective.

In Table \ref{tab:results-pure}, we notice that, surprisingly, the average ranks, averaged across datasets, of \textit{both \texttt{AS} \cite{Liu2024c} ($2.45$) and \texttt{CS} \cite{Ma2024} ($2.73$), being two of the compute-lightest methods in this study, are ahead} of \texttt{SR} \cite{Shi2025} ($2.8$), as the compute-heaviest method, while \texttt{AH} \cite{Li2026} ($4.58$) trails behind \texttt{SL} \cite{Shi2025} ($4.2$) and \texttt{FS} \cite{Yuan2025} ($4.25$). Further, \texttt{SR} \cite{Shi2025} ranks consistently ahead of \texttt{SL} \cite{Shi2025}, highlighting for this model family the value of creating several candidates and performing re-ranking. On $\MC{D}^\TAG{AL}$, \texttt{SR} is even statistically on par in subjective metrics with the reference, meant to represent the upper performance boundary. However, the SAM-Audio methods seem to struggle with longer text prompts ($\MC{D}^\TAG{AC}$, $\MC{D}^\TAG{DR}$), performing best otherwise ($\MC{D}^\TAG{AL}$, $\MC{D}^\TAG{SA}$), highlighting the importance of tests on various datasets. \textit{ALS and GLS agree on the top methods over all datasets,
}
thereby indicating balanced quality and relevance scores.

Each segment in Table \ref{tab:results-spearmans} shows the Spearman's rank correlation coefficients (SRCC) and Pearson correlation coefficients (PCC) between the geometric mean listening score GLS (\ref{eq:gls}) and the instrumental metrics for a particular subset $\tilde{\MC{D}}^{(\cdot)}$ (cf. Section \ref{subsec:slt}). Pooled rows are constructed from all predicted files excluding the references for each dataset. The table does not include FAD, since no per-file metrics are available to compute correlations from. We consider the composite SAM-Audio re-ranking metric \cite{Shi2025} $\text{SAR}=5\cdot\text{CLAP}+\text{SAJ}$ as an additional instrumental metric. We modify SAR, substituting CLAPA for CLAP where it is available to make use of a strong reference-based measure, calling the resulting metric with same weighting $\textit{SARA}$. Using nonparametric bootstrapping with case-resampling yields us 95\% confidence intervals $\pm0.1$ for all pooled values, except AES, where they reach $\pm0.2$. For non-pooled values these confidence intervals are most often in the range between $\pm0.3$ and $\pm0.4$.

In Table \ref{tab:results-spearmans}, we notice that the alignment of instrumental metrics to human judgment is both dataset- and method-dependent, meaning there is no best instrumental metric for all cases.
The best candidate for that role is SARA, almost always in the top three of each row and leading all pooled rows with ``strong'' correlations \cite{Evans1996}, better aligned than SAR in $\tilde{\MC{D}}^\TAG{AL}$, $\tilde{\MC{D}}^\TAG{AC}$, and the same otherwise. \textit{Even for generative methods, with one exception, SARA improves alignment vs.\ SAR, motivating that reference-based metrics should always be considered where references are available.}
The next best-aligned metrics include SARA's constituent metrics SAJ, CLAP, and CLAPA.

\section{Conclusions}\vspace*{-0mm}

\vspace{-0.0mm}
In a thorough benchmark of current language-queried audio source separation (LASS) methods on four data domains, including a subjective listening test, we found no distinct winner for all domains, but identified two methods with overall best ranks, smallest model sizes and computational complexity. We also compared the alignment of instrumental metrics with  subjective listening test scores
and find that a composite metric (SARA), embracing reference-based (where available) and reference-free measures, correlates best with subjective scores. We advocate for reporting on SARA and also CLAPA, CLAP, SAJ, and SAR in future research.

\section{Acknowledgments}
\vspace{-0.0mm}
J. M. von Aspern is funded by iTUBS mbH, Braunschweig, which received funds from NXP Semiconductors N.V., Belgium.

\section{Compliance with Ethical Standards}
This study was conducted retrospectively using human and animal subject data made available in open access. The ethics committee of TU Braunschweig attested no ethical concerns regarding our subjective listening test.

\end{document}